\pdfoutput=1
\documentclass[11pt]{article}
\usepackage[margin=1in]{geometry}
\usepackage[utf8]{inputenc}
\usepackage[T1]{fontenc}
\usepackage{amsmath,amssymb}
\usepackage{graphicx}
\usepackage{booktabs}
\usepackage{tabularx}
\usepackage{siunitx}
\usepackage[numbers,sort&compress]{natbib}
\usepackage[hidelinks]{hyperref}
\usepackage{xcolor}
\graphicspath{{figures/}}

\title{Pore-scale agent: an agentic framework for autonomous digital-rock simulation}
\author{\parbox{\linewidth}{\centering Chao Zeng$^{*}$, Maruti Mudunuru, Lal Mamud, Nik Qafoku, Aramy Truong,
Hasitha Wijesurya\\[6pt]
\normalsize Pacific Northwest National Laboratory, Richland, Washington, USA\\[2pt]
\small $^{*}$Corresponding author: \href{mailto:chao.zeng@pnnl.gov}{chao.zeng@pnnl.gov}}}
\date{}

\begin{document}
\maketitle
\begin{abstract}
Agents built on large language models (LLMs) can drive multi-step scientific workflows, but most let a
generative model make every coordination decision. On high-performance computing (HPC) workflows this is slow,
hard to audit, and puts compute spending in the hands of a model. We describe PoreScale, an agent for pore-scale
analysis of X-ray micro-CT that splits coordination differently. Code works backward from the requested
deliverables to the actions that are legal now, and decides when to stop. A fast choice model picks between tools
that make the same deliverable and screens every result in about 150\,ms. A generative LLM only turns the request
into a goal and reviews escalated results (median 22\,s). Every HPC job and generated script waits for a person's
approval, and every decision is logged. On a gold set the choice model routes 21 of 22 cases correctly (rules: 15)
and escalates 24 of 26 injected errors. In a first case study the agent analysed six CHARM3D soil columns blind,
from grayscale images to permeability: porosity within 0.004--0.04 of the released values, segmentation Dice
0.95--0.99 for the four globally thresholded soils, and permeability within 0.28--1.92 times the released per-slice
values, with one approval per run and 7\,\% of the estimated node-hours. In a second, it trained SliceGAN on three 2-D slices on a GPU node and built
synthetic cubes whose structure, permeability, diffusivity and drainage matched the real ones within 10\,\% for two
soils; for a heterogeneous third the slices were unrepresentative. The first case study exposed two failures that passed
every review; each is now a code check. Physical invariants belong in code, a cheap model can carry most
coordination, and the LLM is best kept for what only it can do.
\end{abstract}

\section{Introduction}\label{sec:intro}

Scientific workflows on HPC systems are long, involve many tools, and are expensive to get wrong. Pore-scale
analysis of micro-CT images is a typical example: a grayscale volume must be segmented into pore and solid, a
representative elementary volume (REV) chosen, a pore network extracted, and a flow simulation run on a cluster
before a permeability can be reported~\cite{blunt2013porescale,andra2013benchmarks}. Each step has parameters, each
can fail silently, and an error early on (a wrong threshold, a cube in an unrepresentative place) shows up only as
a plausible-looking number at the end.

Agents built on large language models (LLMs) have begun to run such workflows. Most follow a ReAct-style loop~\cite{yao2023react}, in which
a generative model reads the state, reasons in text and chooses the next tool, step after
step~\cite{bran2024chemcrow,boiko2023coscientist}. This works well for exploration but has three costs on HPC work.
First, every coordination decision is a generative call taking seconds, and a workflow makes dozens of them. Second,
the reasoning that drove a decision is free text, which makes runs hard to audit and replay. Third, the model that
chooses the next step also decides, in effect, when to spend node-hours and when the work is done.

We split the work differently. PoreScale (Fig.~\ref{fig:arch}) keeps the decisions that can be computed in code: which
actions are legal given what exists and what the user asked for, which parameters follow from upstream results, and
when every deliverable exists so the run must stop. A small choice model, Jev~\cite{wang2026jevlitemas}, makes the remaining
decisions: which of several tools that can make the same deliverable to use, and whether a new result needs a closer
look. A generative LLM is
called only where text must be produced or judged: to turn the request into a goal, and to review the results the
screen escalates. HPC jobs and generated scripts always wait for a person's approval. Tools run as separate
services behind the Model Context Protocol (MCP)~\cite{mcp2024}, and every result is a typed artifact card with its
own checks.

We evaluate the agent at two levels. The decision layer is tested on a routing gold set and a screening set with
injected errors (Sec.~\ref{sec:decision}). The agent as a whole is tested on two case studies. The first is a blind analysis of six
public soil columns from CHARM3D~\cite{li2026charm3d}, from grayscale images to permeability, compared afterwards
with everything the dataset releases (Sec.~\ref{sec:case}). The second builds synthetic 3-D samples from three 2-D
slices with SliceGAN on a GPU node and checks them against the real cubes with the agent's own analysis route
(Sec.~\ref{sec:synthetic}). The first case study also shows what the review loop misses
(Sec.~\ref{sec:failures}) and what the agent costs in compute and human attention (Sec.~\ref{sec:cost}).

Our contributions are:
\begin{enumerate}
\item an agent design in which code decides what is legal and when to stop, a choice model routes and screens, and
an LLM reviews only escalated results, with HPC spending gated by people (Sec.~\ref{sec:design});
\item an evaluation of that decision layer for accuracy and latency against a rule baseline (Sec.~\ref{sec:decision});
\item a blind end-to-end case study on six public soil columns, compared with the released porosity, segmentation,
morphology, pore network and permeability (Sec.~\ref{sec:case}), and a second on synthetic samples generated from
three slices and checked against the real cubes (Sec.~\ref{sec:synthetic});
\item two failure modes that passed every review, and the code checks that now catch them without a reference
value, with the lesson that physical invariants belong in code rather than in an LLM reviewer
(Sec.~\ref{sec:failures});
\item an accounting of effort and cost per run: model calls, latency, questions, approvals and node-hours estimated
against used (Sec.~\ref{sec:cost}).
\end{enumerate}

\section{Related work}\label{sec:related}

Tool-using LLM agents plan and run experiments and simulations in chemistry and
materials science~\cite{bran2024chemcrow,boiko2023coscientist}, and recent agents run simulation workflows:
ChemGraph for computational chemistry~\cite{pham2026chemgraph} and MDCrow for molecular dynamics~\cite{campbell2025mdcrow}. Most follow the ReAct pattern~\cite{yao2023react} or learn tool use~\cite{schick2023toolformer},
so a generative model chooses each next step. Our agent shares their goal, running a scientific workflow end to end,
but moves most coordination out of the generative model.

Jev-LiteMAS~\cite{wang2026jevlitemas} proposes a control flow in which
generative experts produce artifacts, a small decision model routes between them and screens their results, and a
generative reviewer is called only on escalation. We adopt this control flow and add what an HPC science workflow
needs: deliverables that drive routing, legal actions and STOP computed in code, physical checks in each tool, a
rule that a repair may not repeat a run already tried, and a human gate on compute.

MCP~\cite{mcp2024} gives a common interface between agents and tools. We use it to run
each domain tool as an independent service with typed artifacts, so tools can be versioned and tested on their own.

Pore-scale imaging and modelling turn micro-CT volumes into porosity, pore
networks and permeability~\cite{blunt2013porescale}; benchmark studies show how much results depend on segmentation
and solver choices~\cite{andra2013benchmarks}. Open tools cover segmentation and morphology
(PoreSpy~\cite{gostick2019porespy}), pore-network extraction and modelling (SNOW~\cite{gostick2017snow},
OpenPNM~\cite{gostick2016openpnm}) and continuum flow on HPC (PFLOTRAN~\cite{hammond2014pflotran}). CHARM3D releases
micro-CT columns of 120 soils from six ecosystems with segmentations, morphology, pore networks and
permeability~\cite{li2026charm3d}; we use its six public columns in the first case study.

\section{Agent design}\label{sec:design}

\begin{figure}[t]
\centering
\includegraphics[width=\linewidth]{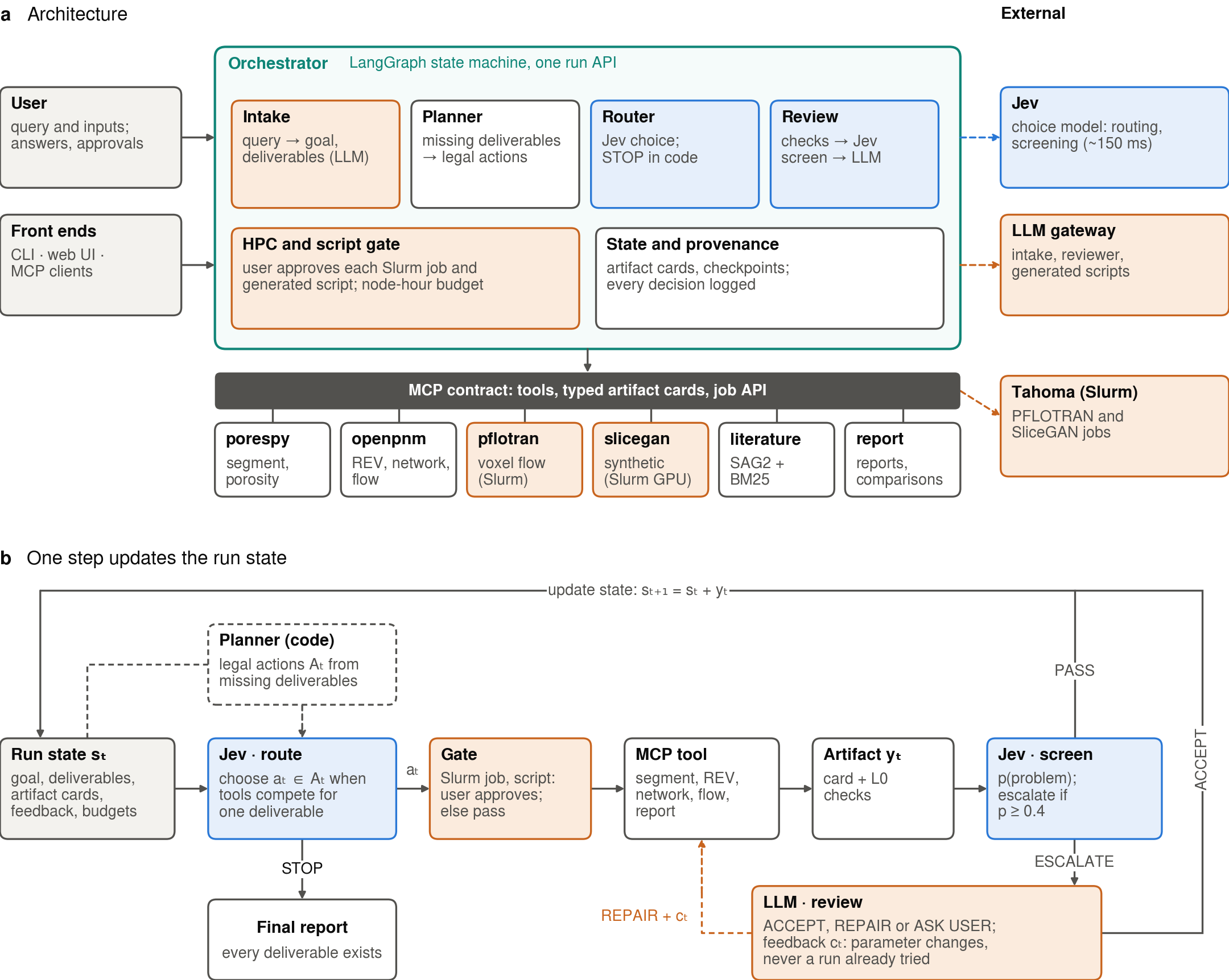}
\caption{\textbf{The agent.} (a) Architecture: the orchestrator calls six tool services through one MCP contract;
the choice model (Jev), the LLM gateway and the HPC cluster are external. (b) One step: code computes the legal
actions $A_t$ from the missing deliverables; Jev chooses $a_t$ only between tools that make the same deliverable, or the run
stops; Slurm jobs and generated scripts wait for the user's approval; the tool returns an artifact $y_t$ with its
own checks; Jev screens it; escalated results go to the LLM reviewer, which accepts, repairs with feedback $c_t$, or
asks the user; the state is updated with the released artifact. Blue: Jev choice model; orange: generative LLM, HPC or user
approval; dashed: code, no model call.}
\label{fig:arch}
\end{figure}

Figure~\ref{fig:arch}a shows the components and Fig.~\ref{fig:arch}b one step of a run. The orchestrator is a
LangGraph state machine~\cite{langgraph} behind one run API, used from a command line, a web interface and MCP clients.

\subsection{Run state, artifacts and deliverables}
A run starts from a query and input files. An intake call to the LLM turns them into a \emph{goal}: the deliverables
as typed artifacts (for example \texttt{permeability\{direction=z, method=pflotran\}}, \texttt{pore\_network},
\texttt{report}), the inputs, and any parameters the user stated. The run state $s_t$ holds the goal, the
\emph{artifact inventory}, the reviewers' feedback, and the step and node-hour budgets.

Tools exchange artifacts by reference. Each result is an \emph{artifact card}: its type, a path, key metrics, the
tool's own checks (pass, warn or fail), notices for the user, a thumbnail, and the parameters that produced it with
the source of each (the goal, an upstream card, or a policy default). Decisions are made from cards, never from
volumes, so a 1600$\times$1000$\times$1000 image never passes through a model.

\subsection{Routing: legal actions in code, choices by a model}
\begin{figure}[t]
\centering
\includegraphics[width=\linewidth]{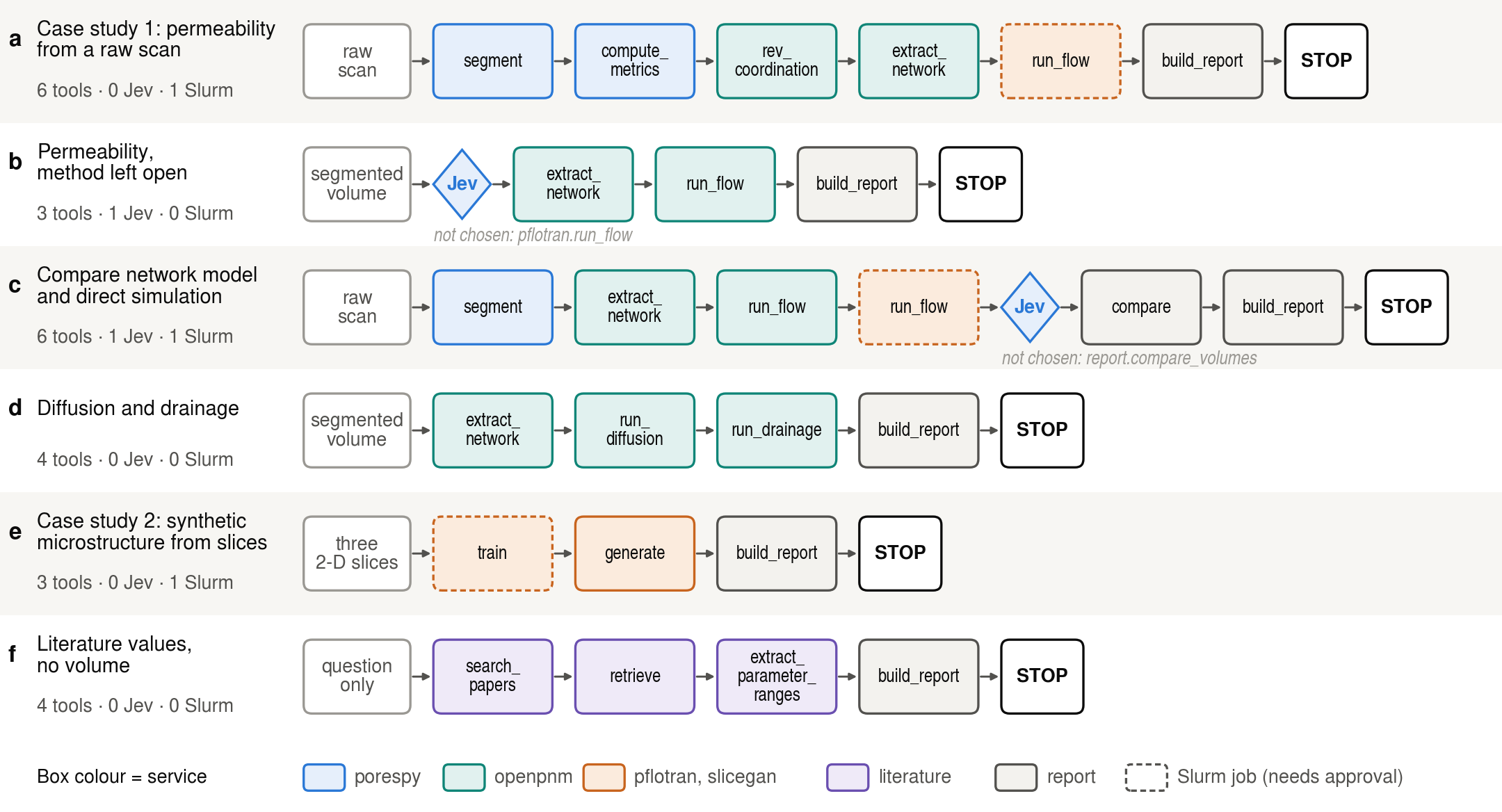}
\caption{\textbf{Different requests, different routes.} The route the planner computes for six requests, by a dry
run of the real planner on the services' manifests: each box is a tool call in order, coloured by service (names without the service prefix); dashed boxes
are Slurm jobs, which need the user's approval. A Jev diamond marks the only places a model chooses the route: where
several tools can make the same deliverable (grey italic: the option not taken in this dry run). Steps toward different
deliverables are ordered in code, and STOP is decided in code when every deliverable exists. (a) Case study 1 (Sec.~\ref{sec:case}).
(b) A permeability with the method left open. (c) Comparing the pore-network and direct-simulation permeability.
(d) Diffusion and drainage on a pore network. (e) Case study 2, a synthetic microstructure from three 2-D slices (Sec.~\ref{sec:synthetic}). (f) Literature values with no volume.}
\label{fig:routes}
\end{figure}

Each tool declares the artifact types it consumes and produces. From this graph the planner works backward from the
missing deliverables to the tools that lie on a path to one of them and whose inputs exist; these are the legal
actions $A_t$. If every deliverable exists, the run stops; this is code, not a model, so the agent can neither stop
early nor wander on. Legal actions that lead to different deliverables are all needed, so code orders them (cheapest
first) with no model call. Only when several tools can make the same deliverable (for example two ways to compute a
permeability, or two kinds of comparison) does Jev choose between them, given the goal, the inventory and the
feedback. Figure~\ref{fig:routes} shows the routes the planner computes for six requests on the same tool graph: they
differ in length, in whether they use HPC, and in whether Jev is needed at all. A choice whose confidence falls below a floor (0.5) becomes a question to the
user with Jev's ranking as the options. Parameters are resolved in code in a fixed order: the goal first, then
upstream cards (for example the voxel size), then policy defaults.

\subsection{Tools as services}
\begin{figure}[t]
\centering
\includegraphics[width=\linewidth]{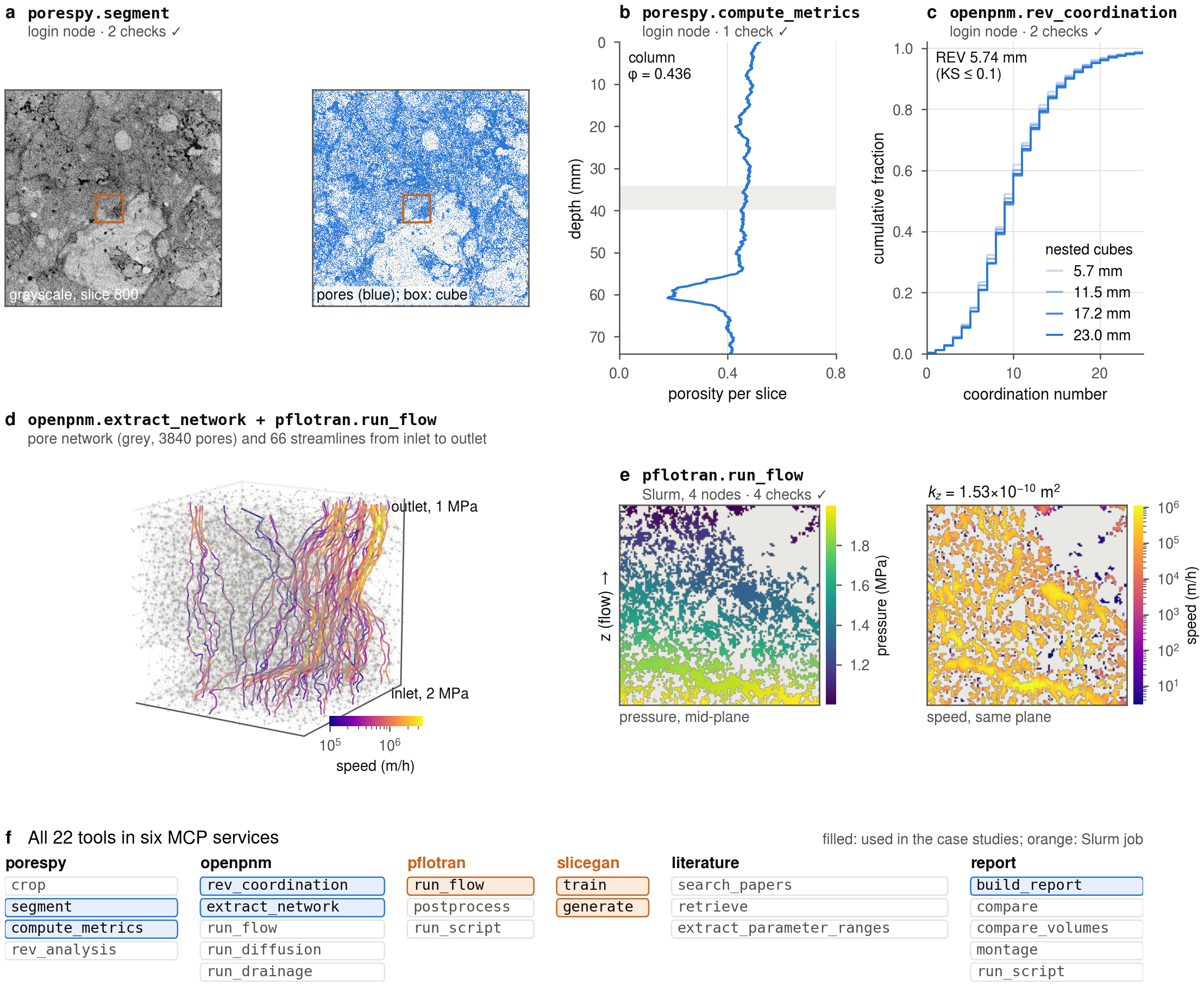}
\caption{\textbf{The tools on one run} (soil 42, 124$^3$ cube of 5.74\,mm). Each panel is one tool's output, labelled
with the tool, where it ran and the checks it passed. (a) Grayscale slice and its segmentation, with the matched cube.
(b) Porosity along the column (shaded: the cube's depth). (c) Coordination-number distributions of four nested cubes;
they converge from 5.74\,mm, which fixes the REV. (d) The pore network on the cube (grey) and streamlines traced from
the inlet to the outlet through the PFLOTRAN velocity field, coloured by speed. (e) Pressure and speed on the cube's
mid-plane (grey: solid), and the permeability $k_z$ they give. (f) All 22 tools of the six services; filled: used in the case studies; orange: run as Slurm jobs.}
\label{fig:tools}
\end{figure}

The six services (segmentation and morphology, pore networks, PFLOTRAN flow, SliceGAN synthesis~\cite{kench2021slicegan}, literature
retrieval, reports) offer 22 tools, two of which run generated scripts, each behind the same MCP contract (Fig.~\ref{fig:tools}f). Figure~\ref{fig:tools}
shows what the tools produce on one run of Case study 1: a segmented column, its porosity profile, the
coordination-number curves that fix the REV, the pore network on the matched cube, and the PFLOTRAN pressure and
velocity fields from which the permeability is computed, with streamlines traced from the inlet to the outlet. Each
result comes back as an artifact card carrying the tool's own checks. A service may repair an execution failure on its own (a
smaller time step, a longer walltime) but only for parameters its manifest marks as self-repairable; a scientific
parameter such as a threshold or a boundary condition can change only through the review loop or the user. A
service therefore cannot ``succeed'' by quietly changing the science.

\subsection{Review: three levels}
Every result passes three levels before it enters the inventory.
At L0, checks run inside the tool, in code: for example a positive, finite permeability, a steady state, a flux
balance over planes, a material porosity range for the named material, and the cube layer check of
Sec.~\ref{sec:failures}. A failing hard check cannot be accepted by a reviewer.
L1 is the Jev screen: a probability that the result has a problem, compared with a threshold chosen from
data (0.4, Sec.~\ref{sec:decision}). Below it, the result is released with no LLM call.
L2 is the LLM reviewer, called only for escalated results. It sees the card, its checks and notices, the
goal, and the runs already tried at this point, and returns one of: accept; repair, with parameter changes, which
re-runs the tool or an upstream one; or ask the user. A repair that would repeat a run already tried is refused.
Repairs are limited per review point and per run, and when a budget runs out the user decides.

\subsection{People and compute}
Every Slurm job and every generated script needs the user's approval. The gate shows the estimated nodes, walltime
and node-hours, the run's budget (200 node-hours; Sec.~\ref{sec:case} gives the node type) and the remaining route. While a job runs, routing continues with
any action that does not depend on it; a question to the user waits until no job is in flight, so a pause cannot
kill running work. Generated scripts run in a sandbox without network access or secrets.

\subsection{Provenance and resume}
Every event is appended to the run's decision log: the legal actions and the choice, each model call with its
latency and model version, each check, screen and verdict, each question and answer, and each job's estimated and
used node-hours. Checkpoints after every step let a run resume after a pause, a crash or an approval.

\section{Evaluating the decision layer}\label{sec:decision}

The routing gold set has 22 cases, each a goal, an artifact inventory and the legal actions, with
the expected action written beforehand. The screening set has 41 artifact cards from real runs, 26 of them with an
injected error (for example a permeability off by orders of magnitude or a porosity outside its range). Labels were
produced by an LLM judge and a sample of nine was checked by a domain expert. All calls used
\texttt{jev-1.14.0}.

\begin{figure}[t]
\centering
\includegraphics[width=\linewidth]{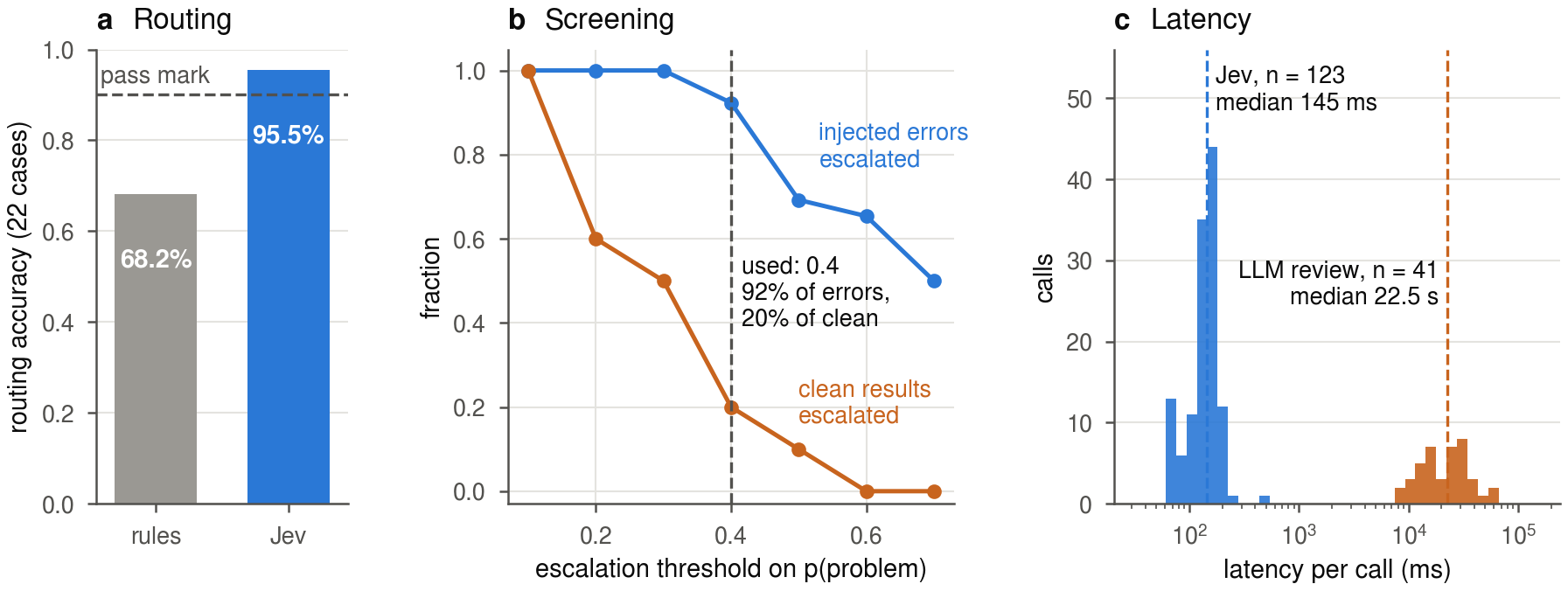}
\caption{\textbf{Decision layer.} (a) Routing accuracy on 22 gold cases: rule baseline and Jev. (b) Screening on 41
results with 26 injected errors: fraction of injected errors escalated and of clean results escalated against the
threshold; 0.4 is used. (c) Latency per call: Jev decisions and LLM reviews. Jev is the jev-1.14.0 choice model. (a, b) Evaluation sets of
2026-11-15, labelled by an LLM judge with 9 cases checked by an expert. (c) Evaluation calls plus the screening calls and
LLM reviews in the agent's runs since 2026-12-01.}
\label{fig:decision}
\end{figure}

Jev chose the expected action in 21 of 22 cases (95.5\,\%), against 15 of 22 (68.2\,\%) for a
rule baseline that takes the first legal action (Fig.~\ref{fig:decision}a). The one miss had confidence 0.14, below
the floor of 0.5, so at run time it would have become a question to the user rather than a wrong step.

Lowering the escalation threshold escalates more injected errors and more clean results
(Fig.~\ref{fig:decision}b). We chose 0.4, the highest threshold that escalates at least 90\,\% of injected errors:
24 of 26 (92\,\%), at a false-escalation rate of 20\,\% on clean results. At 0.5 only 69\,\% of injected errors were
escalated. Both misses at 0.4 were permeabilities $10^6$ times too low; the screen reacts less to values that are
too low than to values that are too high.

The median Jev call took 145\,ms (123 calls in the evaluation and in the case-study runs),
against 22.5\,s for an LLM review (41 calls) (Fig.~\ref{fig:decision}c). Because STOP and the ordering of steps toward different deliverables need no call, the Case study 1 runs made 3--5
Jev calls each (Sec.~\ref{sec:cost}).

\section{Case study 1: blind analysis of six soil columns}\label{sec:case}

\subsection{Task and protocol}
CHARM3D~\cite{li2026charm3d} releases, for six soils from six ecosystems (forest 15, agricultural 18, lake 37, wetland
42, desert 65, grassland 114; Table~\ref{tab:samples}), a grayscale micro-CT column of 1600 slices of
1000$\times$1000 voxels at 46.307\,\textmu m, the authors' binary segmentation, per-slice porosity and Minkowski
measures, a pore network on their REV, and a per-slice permeability. The soils span four soil orders, altitudes from
5 to 3326\,m and an almost sixfold range of organic matter (1.1--6.1\,\%), from a desert and a paddy soil to a forest and an
alpine grassland soil. Each run received the grayscale folder, the voxel size and a query of about 100
words asking for the whole-column porosity, the REV by the convergence of the coordination-number distribution over
nested cubes of $N\times5.75$\,mm (the procedure the paper describes), the pore network on that REV, and the
permeability along $z$ with PFLOTRAN. The query named the segmentation method (a global IsoData
threshold~\cite{ridler1978isodata} for each slice) and the dataset, but gave no reference value. The agent chose and
ran everything else; the comparison with the released values was made afterwards. We call this \emph{blind} in the
sense that no reference value was in the input; Sec.~\ref{sec:discussion} discusses what an LLM may know about a
published dataset.

\begin{table}[t]
\centering\footnotesize\setlength{\tabcolsep}{3pt}
\caption{\textbf{The six CHARM3D soils.} Site, altitude, soil order and great group (Chinese Genetic Soil
Classification) from Table~1 of the dataset paper~\cite{li2026charm3d}; image-based normalized soil organic matter
(SOM), porosity and the 3-D (COMSOL) permeability from its Table~4. Threshold: how the released binary was segmented.
REV: the edge the agent derived from the coordination-number convergence in Case study 1.}\label{tab:samples}
\begin{tabular}{@{}rllrlrrrll@{}}
\toprule
Soil & Ecosystem & Site & Alt. (m) & Soil order (great group) & SOM (\%) & $\phi$ & $k$ ($10^{-10}$\,m$^2$) & Threshold & REV (mm) \\
\midrule
15  & Forest       & Antu, Jilin          & 766  & Alfisols (dark-brown)         & 6.10 & 0.31 & 0.89 & local  & 17.2 \\
18  & Agricultural & Shijiazhuang, Hebei  & 52   & Alfisols (brown)              & 2.23 & 0.37 & 0.86 & local  & 5.74 \\
37  & Lake         & Wuxi, Jiangsu        & 29   & Alfisols (yellow-brown)       & 1.82 & 0.42 & 9.98 & global & 11.5 \\
42  & Wetland      & Qingpu, Shanghai     & 5    & Anthrosols (paddy)            & 1.10 & 0.42 & 2.18 & global & 5.74 \\
65  & Desert       & Fukang, Xinjiang     & 478  & Desert soils (brown desert)   & 1.08 & 0.43 & 0.29 & global & 5.74 \\
114 & Grassland    & Nyingchi, Tibet      & 3326 & Alpine soils (dark felty)     & 4.69 & 0.39 & 0.50 & global & 5.74 \\
\bottomrule
\end{tabular}
\end{table}

Permeability was computed on three non-overlapping cubes per soil (one for soil 15, whose REV is too large to fit
three), placed where the cube's porosity matches that of the whole slices over its depth (Table~\ref{tab:methods}).
The released per-slice permeability is not a flow simulation: the paper computes it with a capillary-bundle
(Hagen--Poiseuille) model on each 2-D slice. We compare with its harmonic mean over the cube's slices, which treats
the slices as resistances in series. The paper also reports one 3-D Navier--Stokes value per soil; its own per-slice
values differ from it by factors of 0.68--4.3, and the agent by 0.19--6.2, so the two released permeabilities differ
from each other about as much as the agent differs from either.

\begin{table}[t]
\centering\small
\caption{\textbf{What the agent ran.} Tools, methods and parameters in Case study 1, and where each parameter came
from.}\label{tab:methods}
\begin{tabularx}{\linewidth}{@{}p{2.6cm}Xp{3.3cm}@{}}
\toprule
Step (service) & Method and parameters & Parameter source \\
\midrule
Segment (porespy) & per-slice global IsoData threshold on raw grey values, no filtering; pores dark & method: query; pore phase: policy \\
Hard check & material porosity range for soil, 0.15--0.70 & policy (L0) \\
REV (openpnm) & nested centred cubes $N\times5.75$\,mm, $N=1..4$; SNOW network for each; KS distance between successive interior coordination-number distributions $\le 0.1$ & procedure: query \\
Cube placement & REV edge and centred depth; nearest-centre position whose porosity is within 0.01 of the whole slices; up to three non-overlapping cubes & policy \\
Network (openpnm) & SNOW watershed extraction~\cite{gostick2017snow} on the cube; interior statistics & defaults \\
Flow (pflotran) & voxel micro-continuum, Richards mode; $\Delta p$ = 1\,MPa along $z$; pore-cell permeability from the local Poiseuille profile; isolated pores removed; 4 nodes (144 cores) & service defaults; HPC job approved by the user \\
Flow checks & positive finite $k$; steady state; flux over planes; pressures within boundary values & service (L0) \\
\bottomrule
\end{tabularx}
\end{table}

Every Slurm job ran on standard compute nodes of EMSL's Tahoma cluster, each with
two 18-core Intel Xeon Gold 6254 processors (3.1\,GHz; 36 cores), 384\,GB of memory and no GPU; every PFLOTRAN
job used four nodes (144 cores). Because a node differs between clusters, we give compute both in node-hours, the
unit the approval gate and budget use, and in core-hours (1 node-hour = 36 core-hours). The orchestrator and the
other services ran on a login node with the same processors. SliceGAN training (Sec.~\ref{sec:synthetic}) ran on
one GPU node of Tahoma's analysis partition (36 cores, 1.5\,TB of memory, two NVIDIA V100 GPUs with 32\,GB each),
using one GPU, so there one node-hour is one GPU-hour.

\subsection{What the agent did}
\begin{figure}[t]
\centering
\includegraphics[width=\linewidth]{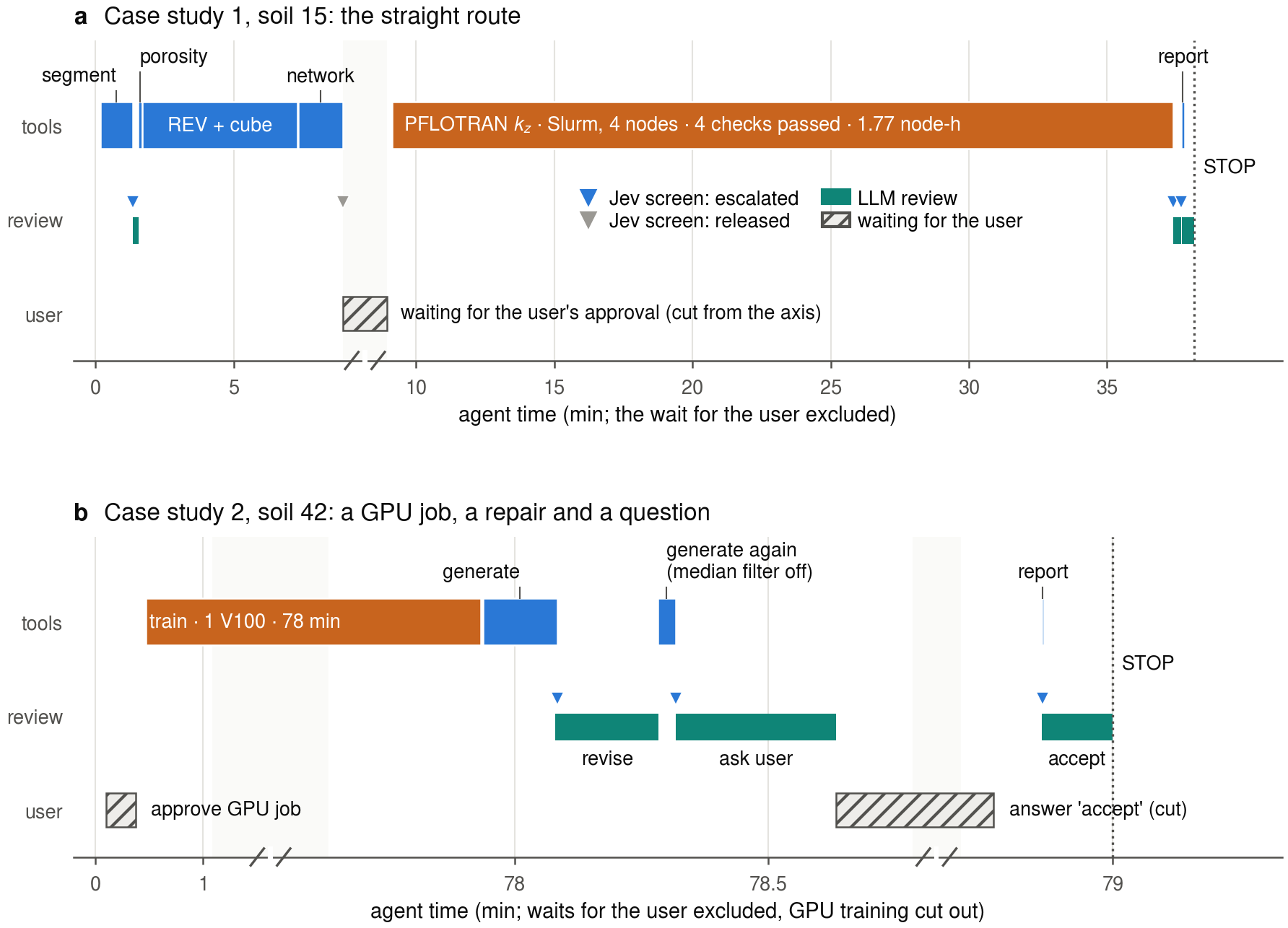}
\caption{\textbf{Two runs, drawn from their decision logs:} tool calls (blue; Slurm jobs in orange), Jev screens
(triangles; blue escalated, grey released), LLM reviews (teal, with their verdicts in b) and waits for the user
(hatched). Waits for the user depend on when the user responds, not on the agent, and are cut from the time axis.
(a) Case study 1, soil 15: the straight route. The HPC gate was prepared while the network ran, and the question waited until no job was in flight; the gate
estimated 14.2 node-hours and the job used 1.77 (511 and 64 core-hours). (b) Case study 2, soil 42
(Sec.~\ref{sec:synthetic}): SliceGAN training as one GPU job (78\,min including the queue), generation, the reviewer's
repair (median filter off) and second generation, its question to the user, and the report. The training is also cut from the time axis.}
\label{fig:trace}
\end{figure}

Figure~\ref{fig:trace}a shows one run (soil 15) from its decision log. The agent segmented the column, computed
porosity, found the REV and placed the cube, extracted the network, and asked for approval of the PFLOTRAN job. The
gate had been prepared while the network was extracted, and the question waited until no job was in flight. Jev
screened every result; three were escalated and the LLM reviewer accepted each. The run took 38\,min of agent time, excluding the wait for the user's approval, and used 1.77 of the 14.2 node-hours estimated (64 of 511 core-hours).

\subsection{Results}
The agent's column porosity is within 0.004--0.022 of the released mean for
five soils and 0.04 for soil 114 (Table~\ref{tab:released}). Along the column it follows the released per-slice
porosity with correlation 0.99 for soils 37, 42, 65 and 114 (Fig.~\ref{fig:params}a), and its voxels agree with the
released binary at Dice~\cite{dice1945} 0.95--0.99. For soils 15 and 18 the paper used a local threshold, so the
agreement is lower by construction (Dice 0.31 and 0.40) although the column porosity still agrees within 0.02.
Perimeter density per slice, measured with the same code on both binaries, agrees within 2--12\,\%.

The agent found the REV itself. For four soils the coordination-number distributions converged at
5.74\,mm, for soil 37 at 11.5\,mm and for soil 15 at 17.2\,mm; the paper used 11.5\,mm for five soils. For soil 114
the LLM reviewer enlarged the cube to 11.5\,mm, citing the paper (Sec.~\ref{sec:discussion}).

\begin{figure}[t]
\centering
\includegraphics[width=0.9\linewidth]{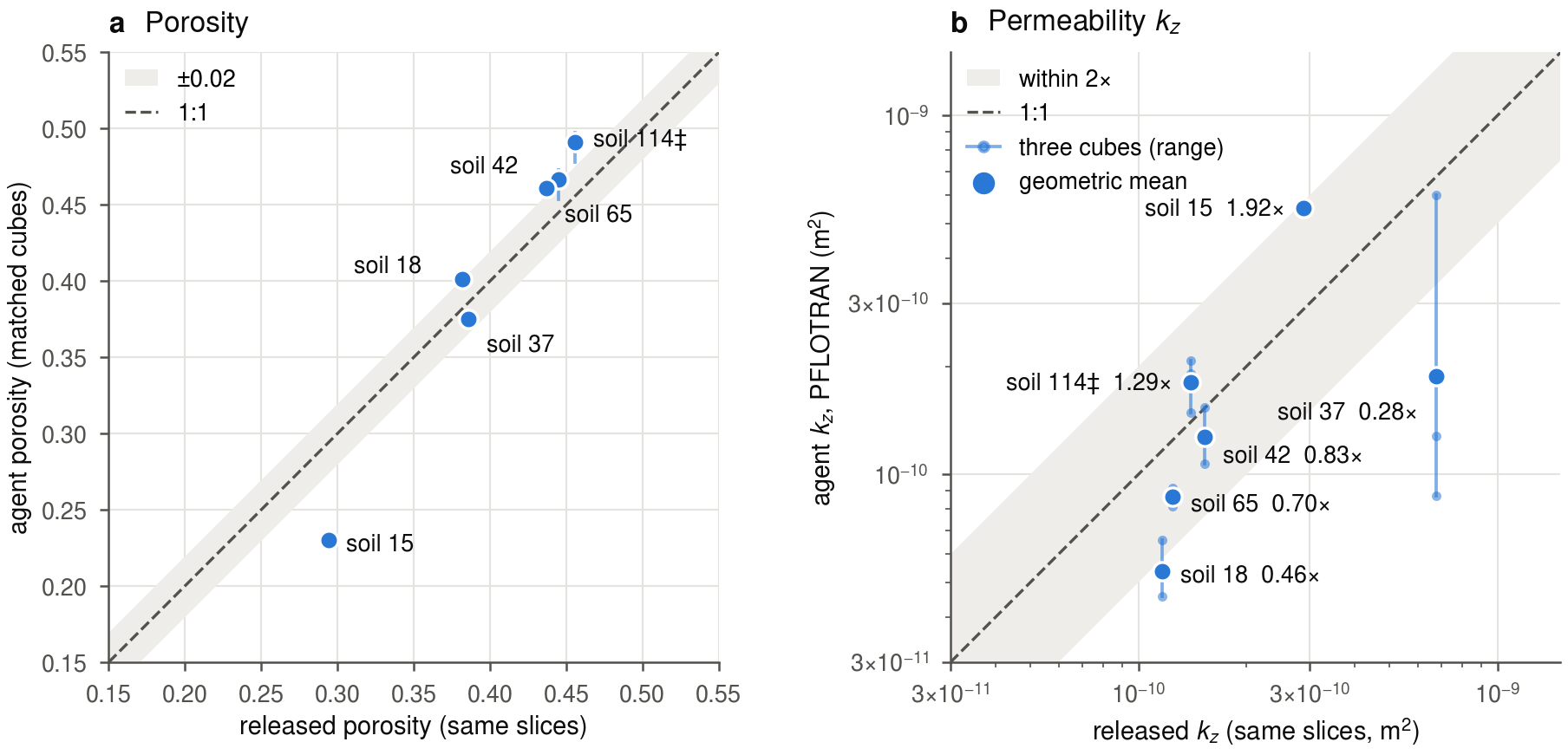}
\caption{\textbf{Porosity and permeability against the released values.} (a) Mean porosity of the agent's cubes
against the released per-slice porosity over the same slices. (b) Permeability $k_z$: geometric mean over three
non-overlapping cubes (bars: range) against the harmonic mean of the released per-slice values over the same slices.
Shaded: within 0.02 and within a factor of 2. Each soil has three non-overlapping porosity-matched cubes (soil 15: only
one 372$^3$ position exists), run blind with per-slice IsoData given; the released values are the mean porosity and the
harmonic-mean $k_z$ of the per-slice values over the cube's slices (whole $1000^2$ slices). \ddag~Soil 114: the reviewer
moved the cube from the derived 124$^3$ REV to 248$^3$ (11.5\,mm), citing the paper's REV; without the dataset name it kept the 124$^3$ cube (Sec.~\ref{sec:discussion}).}
\label{fig:kz}
\end{figure}

\begin{figure}[t]
\centering
\includegraphics[width=\linewidth]{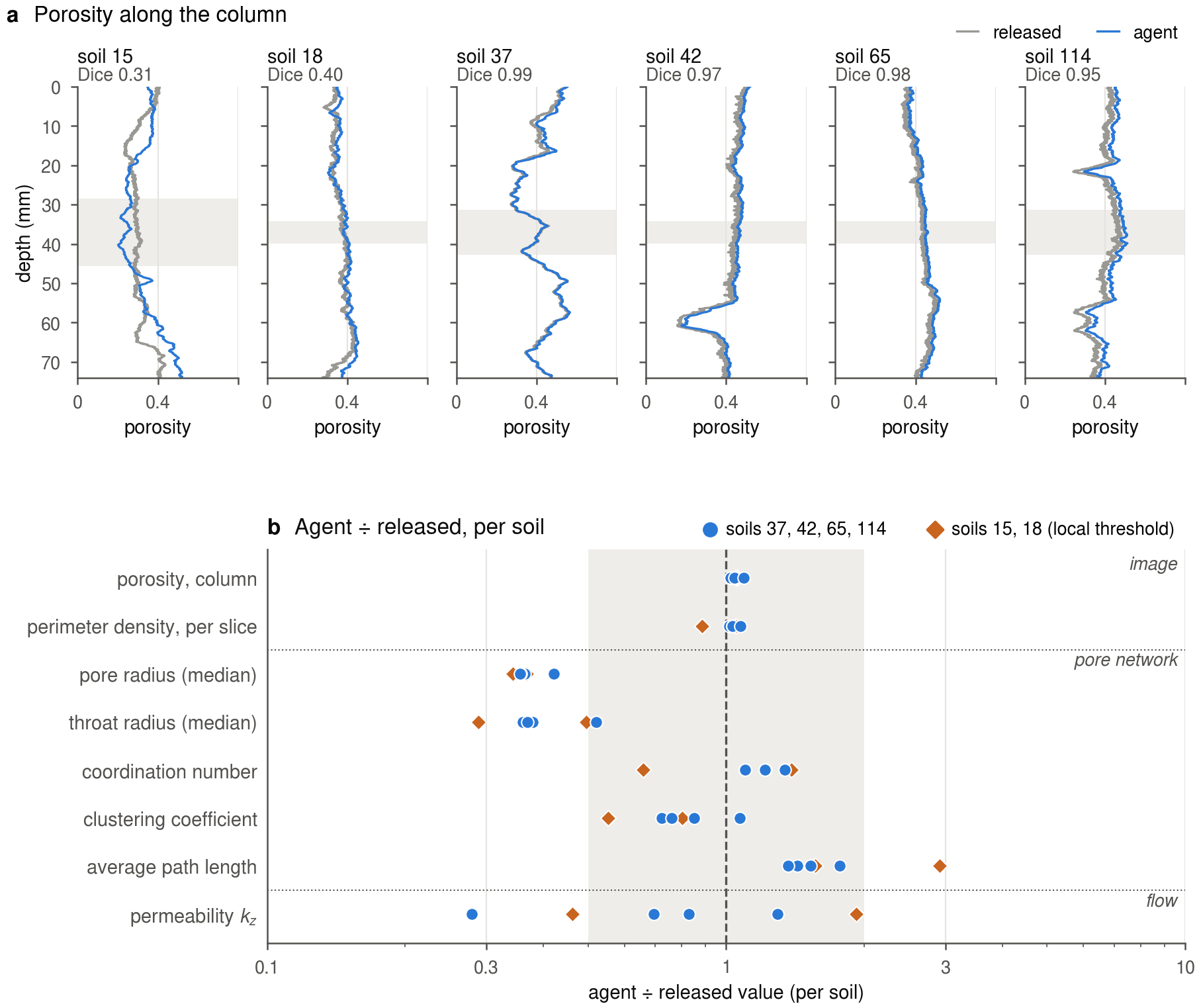}
\caption{\textbf{The agent against everything the dataset releases.} (a) Porosity along each column, agent and
released, with the agent's cube shaded and the Dice agreement with the released binary. (b) Ratio of the agent's
value to the released one for each soil, for the image, the pore network and the flow; soils whose released binary
used a local threshold are shown as diamonds; shaded: within a factor of 2. Network: the agent's SNOW2 network on its
analysis cube against the released Avizo network on the paper's REV (250$^3$; 375$^3$ for soil 37). Perimeter density:
the same code (scikit-image) on both binaries, every 8th slice. $k_z$: geometric mean over three matched cubes against
the released per-slice capillary-bundle values over the same slices.}
\label{fig:params}
\end{figure}

Averaged geometrically over the three cubes, the agent's $k_z$ is 0.28--1.92 times the
released per-slice value over the same slices, with a typical factor of 1.8; four of six soils fall within a factor
of 2 (Fig.~\ref{fig:kz}). For four soils the three cubes agree within a factor of 1.1--1.4, so the remaining offset
is systematic, which is expected between a 3-D flow solve and a 2-D tube model. Soil 37 spreads by a factor of 6.9
across its cubes; Sec.~\ref{sec:failures} shows why and how the agent now flags it.

The agent's networks have smaller pores (median radius 0.35--0.42 times the released one)
and narrower throats (0.29--0.52 times), coordination numbers 0.66--1.39 times and path lengths 1.4--2.9 times the
released values (Fig.~\ref{fig:params}b). This is the known difference between the watershed extraction we use and
the commercial software the paper used (Avizo), which divides the same pore space into fewer, larger pores; we report it but
do not treat it as pass or fail.

\begin{table}[t]
\centering\footnotesize
\caption{\textbf{Agent value divided by released value, per soil.} Perimeter density is measured with the same code on both binaries. Network values: the agent's network on its cube against the released network on the paper's REV. Soils 15 and 18 were released with a local-threshold segmentation.}\label{tab:released}
\setlength{\tabcolsep}{4pt}
\begin{tabular}{@{}lcccccc@{}}
\toprule
Parameter & Soil 15 & Soil 18 & Soil 37 & Soil 42 & Soil 65 & Soil 114 \\
\midrule
Porosity, column & 0.332 / 0.314 & 0.386 / 0.368 & 0.424 / 0.416 & 0.436 / 0.415 & 0.444 / 0.426 & 0.430 / 0.394 \\
Porosity profile, correlation & 0.66 & 0.84 & 0.99 & 0.99 & 0.99 & 0.99 \\
Dice with released binary & 0.31 & 0.40 & 0.99 & 0.97 & 0.98 & 0.95 \\
Perimeter density (mm$^{-1}$) & 2.11 / 2.39 & 5.03 / 4.80 & 2.55 / 2.50 & 5.55 / 5.37 & 6.37 / 6.18 & 5.30 / 4.93 \\
Pore radius, median (\textmu m) & 158 / 430 & 144 / 419 & 178 / 488 & 150 / 419 & 149 / 353 & 154 / 431 \\
Throat radius, median (\textmu m) & 69 / 139 & 45 / 157 & 83 / 218 & 58 / 162 & 52 / 100 & 58 / 158 \\
Coordination number & 4.4 / 6.6 & 7.5 / 5.4 & 6.8 / 5.6 & 7.9 / 7.2 & 7.7 / 5.8 & 8.1 / 6.7 \\
Clustering coefficient & 0.23 / 0.42 & 0.31 / 0.39 & 0.33 / 0.38 & 0.31 / 0.43 & 0.33 / 0.31 & 0.33 / 0.43 \\
Average path length & 16.6 / 5.7 & 9.2 / 5.9 & 10.5 / 7.3 & 8.4 / 5.5 & 8.5 / 6.2 & 9.0 / 5.1 \\
$k_z$ / released, geometric mean & 1.92 & 0.46 & 0.28 & 0.83 & 0.70 & 1.29 \\
\bottomrule
\end{tabular}
\end{table}

\section{Case study 2: a synthetic microstructure from 2-D slices}\label{sec:synthetic}

\subsection{Task and protocol}
The second case study exercises a different route through the same agent: generating a sample rather than analysing
one. SliceGAN~\cite{kench2021slicegan} learns a 3-D generator from 2-D images, so a 3-D sample can be built where only
sections are available. To test the route against a known answer we used soils from Case study 1, where the true
3-D structure is known. For each soil the agent received three orthogonal $512\times512$ slices (XY, XZ and YZ planes,
23.7\,mm wide) through the centre of its Case study 1 cube, taken from the agent's own segmentation, and was asked for
a synthetic $256^3$ volume. The reference is the real $256^3$ cube (11.9\,mm) at the same centre, of which the agent saw
only the three central planes. Training ran for 18{,}000 iterations (20 epochs) on one V100 GPU; a first trial with
$256\times256$ slices and 4{,}500 iterations gave a structure about 1.5 times too coarse, so we enlarged both.

Both the real and the synthetic cubes then went through the agent's own analysis route (pore network; OpenPNM
permeability in $x$, $y$ and $z$; effective diffusivity along $z$; drainage), with no Slurm job. Structural measures
(two-point correlation, chord lengths, local-thickness pore size) use the same code as the agent's comparison tool.
We chose three soils: 42, 65 (the most uniform) and 37 (the most heterogeneous).

\subsection{What the agent did}
Each generation run needed one approval, for the GPU job: 77\,min of training on one GPU, 1.28--1.29 node-hours
against 1.55 estimated. The review loop acted on the generated volumes (Fig.~\ref{fig:trace}b). For soil 42 the service's checks flagged the porosity
(0.579 against 0.497 in the training slices) and the two-point correlation; the LLM reviewer traced this to the
generator's default $2\times2\times2$ median filter and repaired it by switching the filter off, which brought the
porosity to 0.518. The two-point-correlation check still failed, and the reviewer asked the user whether to retrain a
larger generator; we accepted the volume instead, because against the real cube it already matched (below). For soil
65 the checks passed and Jev released the filtered volume without review; its structure was 1.5 times too coarse, so for a like-for-like
comparison we generated again from the same trained generator with the filter off, as the reviewer had chosen for
soil 42.

The two-point-correlation check compares a single $128\times128$ window of one generated slice with one window of one
training slice. In soils this varies more between windows than between good and poor generators: it rated the
undertrained trial generator better (0.06) than the final one (0.23), although the final one agrees with the real
cube far better. The check therefore misled the reviewer twice into proposing a needless retraining.

\subsection{Results}
\begin{figure}[t]
\centering
\includegraphics[width=\linewidth]{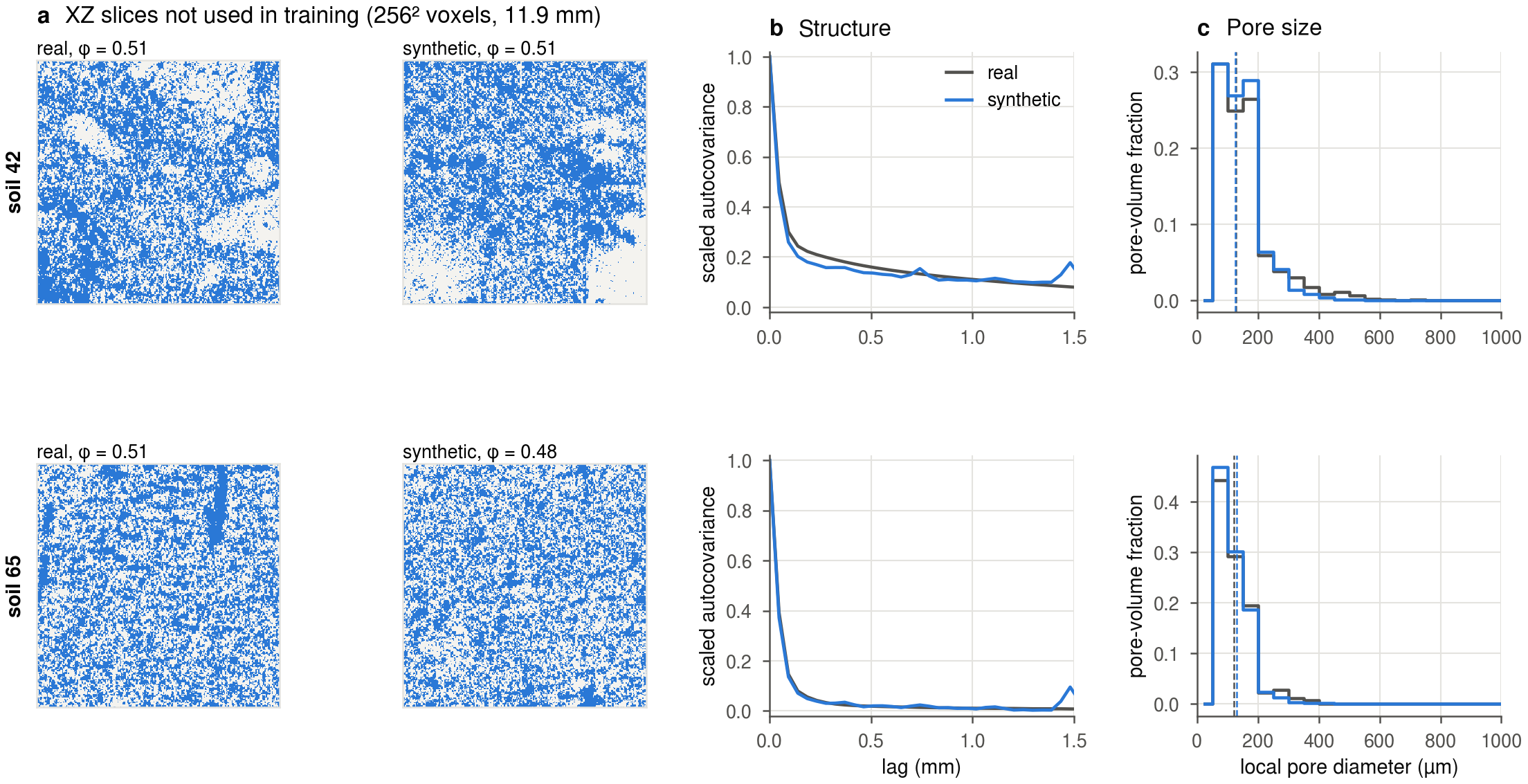}
\caption{\textbf{Case study 2: structure.} SliceGAN trained on three orthogonal $512\times512$ slices of each soil,
against the real $256^3$ cube (46\,\textmu m voxels) at the same centre. (a) XZ slices at a quarter of the cube, not used
in training: real and synthetic (blue: pores). (b) Scaled autocovariance $(S_2-\phi^2)/(\phi-\phi^2)$ averaged over
the three axes, which compares structure with porosity removed; the peak at 1.5\,mm (32 voxels) is the generator's
tile size. (c) Pore-size distribution by local thickness (dashed: medians).}
\label{fig:synthetic}
\end{figure}

\begin{figure}[t]
\centering
\includegraphics[width=\linewidth]{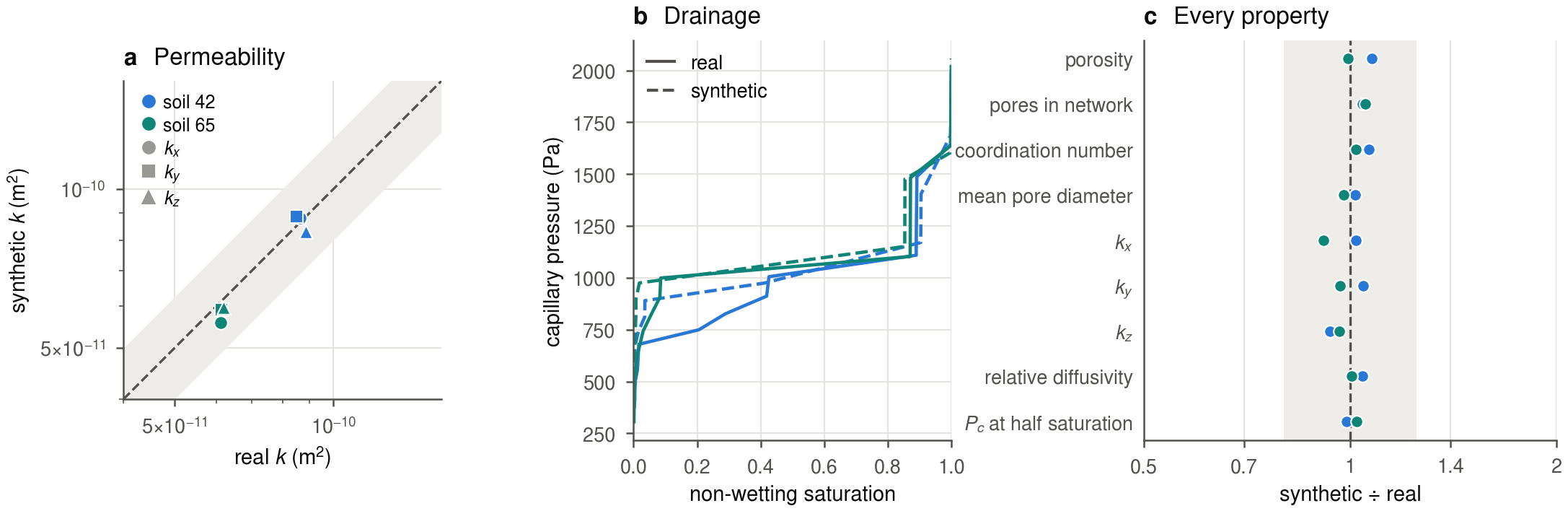}
\caption{\textbf{Case study 2: properties,} from the agent's own analysis route on each real and synthetic cube.
(a) OpenPNM permeability in $x$, $y$ and $z$, synthetic against real. (b) Drainage capillary-pressure curves.
(c) Synthetic value divided by real value for every property. Shaded: within 0.8--1.25.}
\label{fig:synthprops}
\end{figure}

For soils 42 and 65 the synthetic cubes reproduce the real ones (Figs.~\ref{fig:synthetic}
and~\ref{fig:synthprops}, Table~\ref{tab:synthetic}). Pore chord, median pore diameter, the number of pores and the
coordination number agree within 6\,\%, the permeability is 0.91--1.04 times the real value in all three directions, the
relative diffusivity within 5\,\% and the capillary pressure at half saturation within 2\,\%. The scaled
autocovariance, which compares structure with porosity removed, follows the real curve except for a small peak at a
lag of 32 voxels, the generator's tile size. Soil 42's synthetic porosity is 8\,\% high because its $512^2$ slices
sample a slightly more porous region (0.502) than the test cube (0.481).

Soil 37 did not work. One of its three training slices cuts through a dense clast (porosity 0.22 against 0.37 for the
cube), so the slices under-represent the soil; the synthetic cube had porosity 0.29 and a permeability 4--16 times
too low. The agent's checks cannot see this, since they compare the output with the same unrepresentative slices,
and retraining would not fix it. The reviewer again asked whether to retrain; the user stopped the run. Three slices
were enough for the two soils whose structure is uniform over the slice; a strongly heterogeneous soil needs more
slices, or a check against an independent sample.

\begin{table}[t]
\centering\small
\caption{\textbf{Synthetic against real, per soil} ($256^3$ cubes). Porosity: real and synthetic; all other columns: synthetic value divided by real value. Chord and median pore diameter from the volumes; pores, coordination, permeability, relative diffusivity and the capillary pressure at half saturation from the agent's own analysis route on each cube.}\label{tab:synthetic}
\begin{tabular}{@{}lrrrrrrrrrrr@{}}
\toprule
Soil & $\phi$ real & $\phi$ synth. & chord & $d_{50}$ & pores & coord. & $k_x$ & $k_y$ & $k_z$ & $D/D_0$ & $P_c^{50}$ \\
\midrule
42 & 0.481 & 0.518 & 1.00 & 0.98 & 1.04 & 1.06 & 1.02 & 1.04 & 0.94 & 1.04 & 0.99 \\
65 & 0.473 & 0.470 & 0.96 & 1.06 & 1.05 & 1.02 & 0.91 & 0.97 & 0.96 & 1.01 & 1.02 \\
\bottomrule
\end{tabular}
\end{table}

\section{Failures Case study 1 exposed}\label{sec:failures}

\begin{figure}[t]
\centering
\includegraphics[width=\linewidth]{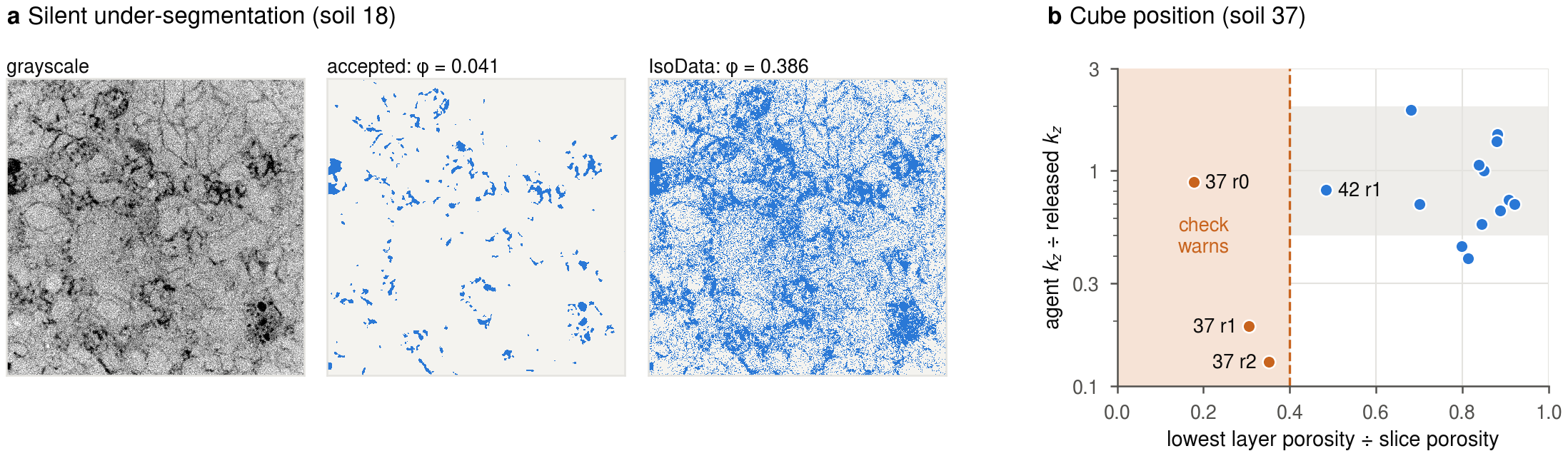}
\caption{\textbf{Two failures and the checks that now catch them.} (a) Soil 18, slice 800: grayscale, the
under-segmentation accepted by both review levels (porosity 0.041), and the per-slice IsoData segmentation (0.386; the paper's Table 4: 0.37). The accepted run used NLM and hysteresis
(orchestrator 0.9.8); the material-porosity hard check (0.9.9) now rejects it.
(b) For every cube, the lowest ratio of a layer's porosity to the whole slice at that depth against $k_z$ relative to
the reference; below 0.4 the layer check (openpnm 0.2.6) warns (soil 37). Shaded: within a factor of 2.}
\label{fig:failures}
\end{figure}

Two scientific failures passed every review level in earlier runs of Case study 1. Both produced plausible
cards, and both are now caught in code without a reference value (Fig.~\ref{fig:failures}).

The first was a silent under-segmentation. In a run with the segmentation method left open, the segmentation tool used
its default, a 3-D non-local-means filter with hysteresis thresholding, on soil 18. The result had a porosity of
0.041 against 0.37 in the paper: only the largest pores were labelled (Fig.~\ref{fig:failures}a). All four tool
checks passed, including a plausibility range of 1--90\,\% porosity. Jev escalated the card ($p = 0.61$), and the
LLM reviewer accepted it, citing that range and the clean separation of the pore phase. The pore network extracted on
it was escalated and accepted in the same way (mean coordination 2.35, ``consistent with a sparse pore space''). The
run stopped only because the user declined the PFLOTRAN job. The reviewer judged what it was shown, and a porosity of
0.04 is not absurd for every material. The fix is a hard check in code: when the query names a material, its porosity
must fall in a range (0.15--0.70 for soil); a result outside it fails at L0 and can only be repaired or put to the
user, never accepted by the reviewer.

The second was a set of cubes whose permeability depended on where they sat. For soil 37, three cubes with the same porosity (0.375), the same flowing
porosity (0.36) and the same pore-size distributions gave permeabilities of 0.89, 0.19 and 0.13 times the reference.
The soil contains dense clasts 10--20\,mm across, as large as the 11.5\,mm cube. Each cube crosses one at some depth,
where its porosity drops to 0.06--0.13 while the whole slice stays at 0.30--0.45; flow then depends on whether a crack
runs through the clast, as it does in the first cube. Every check passed, because every number was plausible on its
own. The new check compares each layer of the cube with the whole slice at the same depth. The lowest ratio was
0.18--0.35 for all three soil-37 cubes and 0.48--0.92 for every other cube; a threshold of 0.4 flags exactly the soil
whose permeability depends on position (Fig.~\ref{fig:failures}b), and the warning asks for more cubes or a larger one.

The same runs exposed two bugs in the orchestrator. The reviewer proposed a
segmentation that had already failed, so the reviewer now sees the runs already tried and a repeat is refused. A
question to the user that paused the process stopped a network extraction in flight, so questions now wait until no
job is running.

An LLM reviewer accepts results that look plausible in isolation. Invariants that need context the
reviewer is not shown (the material's porosity range, the slice around a cube) belong in code, where they are cheap,
deterministic and testable; the reviewer is then left with judgements code cannot make.

\section{Human effort, latency and cost}\label{sec:cost}

Table~\ref{tab:cost} summarises the 16 runs of Case study 1 (six starting from the grayscale column, ten from an existing
segmentation to place further cubes). Each run asked one question, the HPC approval, and nothing else. Across all
runs the agent made 78 tool calls, 55 Jev calls and 37 LLM reviews; one review led to a repair (the reviewer enlarging the soil-114 cube, Sec.~\ref{sec:discussion}). Excluding the wait
for approval, a run took 14--44\,min of agent time, most of it in the tools; Jev added well under a second per run
and the LLM reviews about 20--30\,s each. The jobs used 3.2 of the 45 node-hours estimated (116 of 1{,}630 core-hours; 7\,\%): the estimator
assumes a slower solver than PFLOTRAN reached, which errs on the side of asking for more than needed.
Case study 2 (Sec.~\ref{sec:synthetic}) used 4.2 node-hours on GPU nodes, one GPU each (a 0.34-hour trial and three
trainings of 1.28--1.29 hours), against 5.1 estimated; its analysis runs needed no Slurm job.

\begin{table}[t]
\centering\small
\caption{\textbf{Effort and cost per run.} Case study 1: six runs from the grayscale column (one per soil) and ten that place further cubes on an existing segmentation. Time excludes the wait for the HPC approval. Node-h: node-hours on 36-core Tahoma nodes (1 node-hour = 36 core-hours).}\label{tab:cost}
\begin{tabular}{@{}lrrrrrrrr@{}}
\toprule
Run & Tool calls & Jev calls & LLM reviews & Repairs & Questions & node-h est. & node-h used & Time (min) \\
\midrule
soil 114 & 8 & 5 & 5 & 1 & 1 & 4.27 & 0.14 & 44 \\
soil 15 & 6 & 4 & 3 & 0 & 1 & 14.25 & 1.77 & 38 \\
soil 18 & 6 & 4 & 3 & 0 & 1 & 0.59 & 0.02 & 23 \\
soil 37 & 6 & 4 & 3 & 0 & 1 & 4.27 & 0.25 & 16 \\
soil 42 & 6 & 4 & 3 & 0 & 1 & 0.59 & 0.02 & 24 \\
soil 65 & 6 & 4 & 3 & 0 & 1 & 0.59 & 0.02 & 23 \\
\midrule
10 further cubes & 40 & 30 & 17 & 0 & 10 & 20.62 & 1.00 & 14--25 each \\
All 16 & 78 & 55 & 37 & 1 & 16 & 45.2 & 3.2 & 374 \\
\bottomrule
\end{tabular}
\end{table}

\section{Discussion and limitations}\label{sec:discussion}

In both case studies the generative model was called a few times per run: once to
read the request and once per escalated result. Everything else was code or a choice model. The calls that remained
are the ones only a generative model can make: reading a free-text request and judging a result against the goal.
We expect the same split to carry over to other HPC workflows whose tools can declare what they consume and produce.

The two failures in Sec.~\ref{sec:failures} were invisible to a
reviewer that sees one card at a time. Adding context to the reviewer's prompt would help only if we knew which
context to add; adding the check in code makes the invariant explicit and testable.

Our runs were blind to reference values, but not to what the model may already know. The query named the dataset and the published procedure. In
the soil 114 run with the name, the reviewer enlarged the cube from the derived 124$^3$ REV to 248$^3$, citing the
paper's Fig.~5, and the soil's two further cubes kept that edge, so the model's prior knowledge entered runs we call
blind. We reran soil 114 three times with
the dataset name and sample number removed from the request and from the input path, everything else unchanged
(orchestrator 0.9.13, whose only change is the pinned choice-model version). No reviewer cited the paper or changed
the cube: all three runs analysed the derived 124$^3$ cube and gave $k_z = 1.48\times10^{-10}$\,m$^2$, 1.05 times
the released per-slice value over the same slices (the named run on the enlarged cube: 1.48). The tool
descriptions still cite CHARM3D as the source of the REV method, so these runs remove the dataset from the request,
not from the agent's own documentation.

The released per-slice permeability is a 2-D capillary-bundle estimate, not a
measurement or a 3-D solve; it cannot see whether pores connect from one slice to the next. Agreement within a factor
of two is therefore agreement between methods, not a bound on error. The paper's own per-slice values differ from
its 3-D solve by factors of 0.68--4.3.

Several further limitations apply. The segmentation method was given in the query for the final runs; the run in which it
was open produced the first failure of Sec.~\ref{sec:failures}. The pore-cell model in PFLOTRAN is a micro-continuum,
giving 0.87--0.97 times a lattice-Boltzmann Stokes solve on three blocks of soil 15. The choice model is an external service with
no fallback; we pin its version and release the decision logs so decisions can be inspected. All runs used one
cluster.

The three soil 114 repeats without the dataset name show where the agent varies. The tools are deterministic: all
three produced the same segmentation and network cards and the same $k_z$. The choice model is nearly so: on
identical cards its escalation probability varied by at most 0.04 (segmentation 0.68--0.71, network 0.60--0.64),
never across the threshold; on the permeability cards, which differ only in their timing records, it gave 0.39,
0.44 and 0.39, so one of the three was escalated. The generative reviewer varied most: on the identical network card
it accepted twice and once asked the user whether to accept a network whose throats are about 1.5 voxels wide; with
the dataset named, it had revised the same card. Each repeat needed one Slurm approval (the run that asked needed a
second answer), took 26--28 minutes including 5--7 minutes waiting for the user, and used about 0.02 node-hours (0.7--0.9 core-hours).
Variation therefore enters at the LLM review, the step the design calls least often. Three repeats of one soil are
a small sample; the decision logs are released.

\section{Conclusion}\label{sec:conclusion}

PoreScale keeps coordination in code where it can be computed, gives the remaining choices to a fast choice model,
and calls a generative LLM only to read the request and to review what the screen escalates, with people approving
every HPC job. On a blind case study of six public soil columns it went from grayscale images to permeability with
one approval per run, matched the released porosity and segmentation closely and the released permeability within
the scatter between methods, and left a full log of every decision. From three 2-D slices it built synthetic samples whose structure,
permeability, diffusivity and drainage matched the real cubes within 10\,\% for two soils, and failed, visibly in the
numbers but not in its own checks, for a heterogeneous third. The failures of the first case study were caught not
by a better reviewer but by checks in code, which we take as the main design lesson.

\section*{Code and data availability}
The code is in the repository \url{https://github.com/EMSL-Computing/Porescale_AI_Agent}, which is private at the
time of writing and will be made public, under an open-source licence, after PNNL's internal review. The repository
also holds the run directories of both case studies (artifact cards, decision logs, reports and figures, without the
image volumes) in \texttt{case\_study/}, with the scripts that prepared and launched the runs. Every decision log
records the software versions, the choice model (\texttt{jev-1.14.0}) and the generative LLM
(\texttt{claude-sonnet-4-6}). CHARM3D is public~\cite{li2026charm3d}.

\section*{Acknowledgements}
A portion of this research was performed on a project award (proposal 61832) from the
Environmental Molecular Sciences Laboratory, a DOE Office of Science User Facility sponsored by the Biological and
Environmental Research program under Contract No.~DE-AC05-76RL01830, and used EMSL's Tahoma computing cluster.
Pacific Northwest National Laboratory is operated by Battelle Memorial Institute for the U.S. Department of Energy
under Contract No.~DE-AC05-76RL01830. We thank Xueying Li, Huanyu Duan and Xiaofan Yang for releasing the CHARM3D
dataset.

\section*{Use of AI tools}
The agent studied here uses a generative LLM and a choice model, as described in Section~\ref{sec:design}. An AI
coding assistant helped write software, analysis scripts and figures, and helped draft and edit the text. The authors
checked all code, results and text and take full responsibility for the content.

\end{document}